\documentclass[twocolumn, aps,prl,reprint,preprintnumbers,amsmath,amssymb,superscriptaddress]{revtex4-2}
\usepackage{float}
\pdfoutput=1
\usepackage{booktabs}
\usepackage{siunitx}
\usepackage[version=4]{mhchem}
\usepackage{threeparttable}
\usepackage{newtxtext}
\usepackage{newtxmath}
\usepackage{graphicx}
\usepackage{bm}
\usepackage{xfrac}
\usepackage{dblfloatfix}
\usepackage[dvipsnames]{xcolor}
\newcommand\myshade{85}
\definecolor{a}{HTML}{05bc61}
\usepackage{hyperref}
\hypersetup{
    linkcolor  = a!\myshade!black,
  citecolor  = a!\myshade!black,
  urlcolor   = a!\myshade!black,
  colorlinks = true,
}

\usepackage[utf8]{inputenc}
\usepackage{amsmath}
\usepackage{setspace}
\usepackage{siunitx}
\usepackage[T1]{fontenc}
\usepackage{xfrac}

\begin{document}

\title{Mitigating the Propagation of Radiolytic Damage via Perdeuteration}

\author{Ambarneil Saha}
\email{asaha2@lbl.gov}
\affiliation{National Center for Electron Microscopy, Molecular Foundry, Lawrence Berkeley National Laboratory, Berkeley, California 94720, USA}

\author{Shervin S. Nia}
\affiliation{California NanoSystems Institute, University of California, Los Angeles, California 90095, USA}

\author{Mahir Manna}
\affiliation{Department of Physics, Arizona State University, Tempe, Arizona 85281, USA}

\author{Mehagan S. Hopkins}
\affiliation{Molecular Biophysics and Integrated Bioimaging Division, Lawrence Berkeley National Laboratory, Berkeley, California 94720, USA}
\affiliation{Department of Biochemistry and Biophysics, University of California, San Francisco, California 94158, USA}

\author{James M. Holton}
\affiliation{Molecular Biophysics and Integrated Bioimaging Division, Lawrence Berkeley National Laboratory, Berkeley, California 94720, USA}
\affiliation{Department of Biochemistry and Biophysics, University of California, San Francisco, California 94158, USA}
\affiliation{Stanford Synchrotron Radiation Lightsource, SLAC National Accelerator Laboratory, Menlo Park, California 94025, USA}

\author{\\Corie Y. Ralston}
\affiliation{Molecular Biophysics and Integrated Bioimaging Division, Lawrence Berkeley National Laboratory, Berkeley, California 94720, USA}
\affiliation{Biological Nanostructures Facility, Molecular Foundry, Lawrence Berkeley National Laboratory, Berkeley, California 94720, USA}

\author{Steve W. Shelton}
\affiliation{Biological Nanostructures Facility, Molecular Foundry, Lawrence Berkeley National Laboratory, Berkeley, California 94720, USA}

\author{Sandhya Susarla}
\affiliation{Department of Materials Science and Engineering, Arizona State University, Tempe, Arizona 85281, USA}

\author{Matthew H. Mecklenburg}
\email{mecklenburg@ucla.edu}
\affiliation{California NanoSystems Institute, University of California, Los Angeles, California 90095, USA}
\affiliation{Universit\'e Grenoble Alpes, CEA, IRIG--MEM, F-38000 Grenoble, France}

\author{Peter Ercius}
\email{percius@lbl.gov}
\affiliation{National Center for Electron Microscopy, Molecular Foundry, Lawrence Berkeley National Laboratory, Berkeley, California 94720, USA}

\begin{abstract}
Isotopic substitution provides unique insight into the reactivity of organic molecules. Nevertheless, kinetic isotope effects remain underexplored as methods to probe the complex physicochemical reactions initiated by ionizing $\beta$ radiation. Here we analyze the radiolytic damage inflicted by keV-scale electrons and X-rays to crystalline $p$-terphenyl and its isotopologue, $p$-terphenyl-$d_{14}$, from three experimental vantage points spanning a wide range of probe sizes, incident wavelengths, and flux densities. We use the intensities of Bragg reflections, the radii of beam-induced impact craters, and the vibrational frequencies of sp$^2$ C--H and C--D covalent bonds as metrics. Across all three modalities—i.e., electron and X-ray diffraction, virtual dark-field imaging, and vibrational electron energy-loss spectroscopy—we show that perdeuteration of the polycyclic aromatic hydrocarbon scaffold reduces the effects of radiolytic damage. We propose a mechanism rooted in downstream radiation chemistry. In sum, these multimodal experiments establish isotopic substitution as a chemically informed strategy for both mitigating and mechanistically probing radiolytic damage.
\end{abstract}

\maketitle

\begin{figure*}
\includegraphics[width=\linewidth]{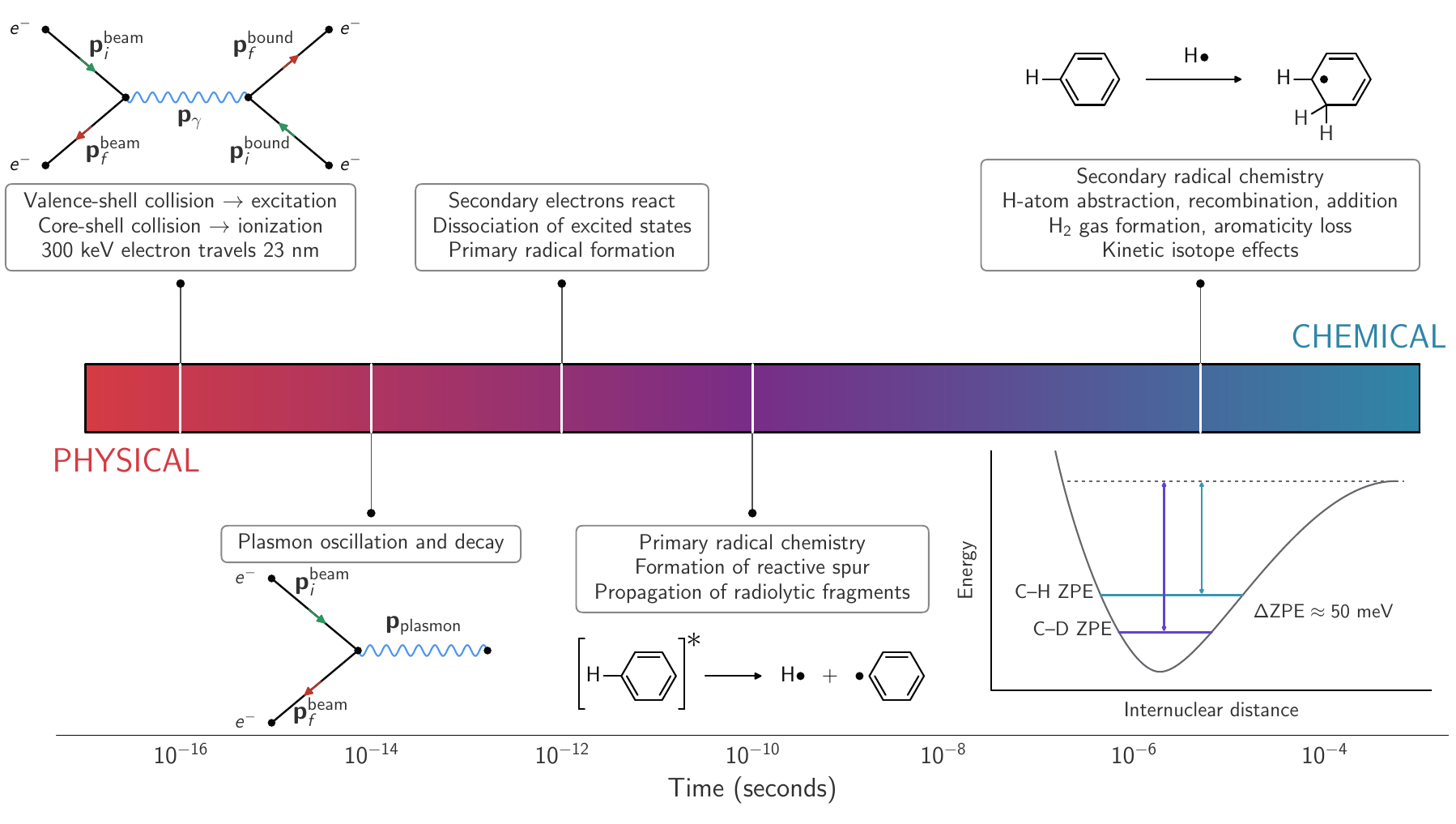}
\caption{\label{fig:fig1}\textbf{Approximate timeline of electron beam-induced processes in radiolysis.} From left to right: Feynman-type diagrams illustrating primary inelastic electron-electron scattering and plasmon oscillation, liberating low-energy secondary electrons; dissociation of an electronically excited molecule into an H atom and a phenyl radical, cleaving a C--H bond; representative secondary chemical reaction involving the dearomatization of an intact molecule by a diffusing H atom, producing a cyclohexadienyl-type radical. Bottom right plot illustrates the difference in vibrational zero-point energies caused by isotopic substitution, leading to a strengthened C--D bond.}
\end{figure*}

\textit{Introduction}—Ionizing radiation sparks a cascade of transformations in organic molecules \cite{Mozumder1999-yu}. This progression is described in three overlapping stages \cite{Mozumder1999-yu, Yoruk2025-fy}: physical, physicochemical, and chemical (Fig. \ref{fig:fig1}). During the physical stage, incident particles transfer energy to bound electrons in irradiated atoms, releasing mobile secondary electrons. Next, during the physicochemical stage, secondary electrons undergo inelastic collisions with proximal atoms, breaking covalent bonds and generating concentrated spurs of reactive intermediates such as free radicals. Finally, during the chemical stage, these transient species diffuse and propagate via homolytic abstraction, addition, and disproportionation reactions. Together, these transformations—collectively termed \textit{radiolytic damage}—irreversibly destroy the specimen.

\begin{figure*}
\includegraphics[width=2.9in]{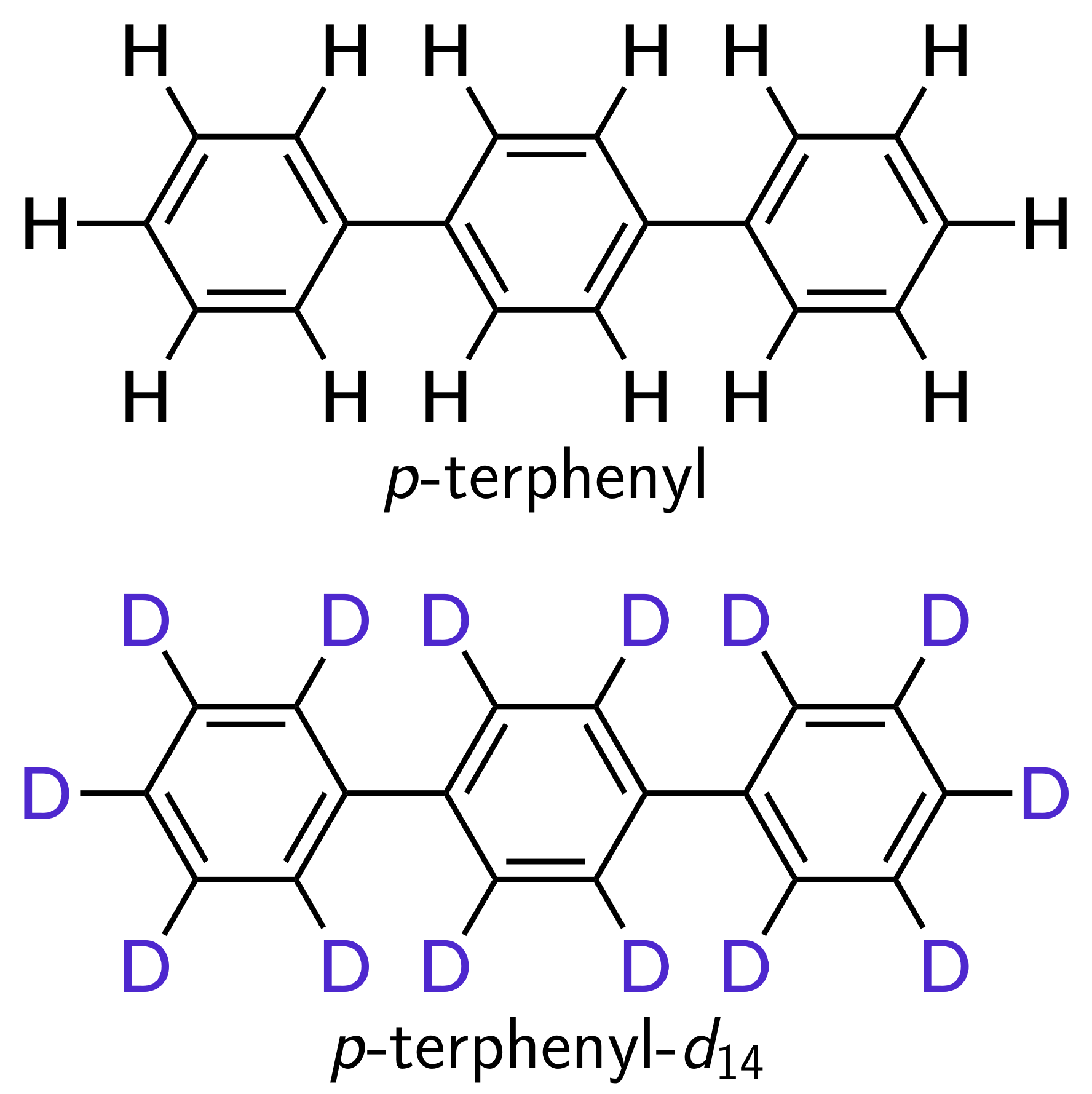}
\caption{\label{fig:fig2}\textbf{Molecular structures of $p$-terphenyl and $p$-terphenyl-$d_{14}$.}}
\end{figure*}

Although the physics of primary beam-specimen interactions has been well-characterized in terms of stopping power \cite{MJ-Berger-JS-Coursey-MA-Zucker-and-J-Chang2017-vo, Dickerson2024-je} and scattering cross-sections \cite{Lenz1970-pn}, less is understood about the complex secondary chemistry that occurs downstream. This gap is particularly relevant in solid-state transmission electron microscopy (TEM). In TEM, radiolytic damage inflicted by keV-scale incident electrons is the “fundamental limit” \cite{baker_chapter_2010} constraining the interrogation of chemically and biologically relevant specimens. Several analyses of beam sensitivity in TEM have emphasized some variant of the ratio between elastic and inelastic scattering cross-sections $\sigma_{\mathrm{el}}/\sigma_{\mathrm{inel}}$ as one proxy for damage \cite{Parsons1972-yf, Escovitz1976-ay, Egerton1976-dg, Henderson1995-xt, Peet2019-oa}. Since electron beam-induced radiolysis of organic molecules is initiated by inelastic electron-electron scattering, cross-sections provide a logical place to start. 

Nevertheless, because cross-sections describe the probability of primary scattering events, they cannot meaningfully capture differences in radiosensitivity arising from chemical bonding and reactivity. One salient example is aromaticity. Delocalized $\pi$-orbitals can redistribute electronic excitation and stabilize reactive intermediates via pathways unavailable to aliphatic molecules, blunting the extent to which a primary inelastic collision inflicts irreversible radiolytic damage \cite{Tabuse2001-iw, Ferry2012-hs}. For instance, nonaromatic glycine and aromatic phthalocyanine differ 75-fold in critical fluence \cite{Egerton2019-hx} despite $\sigma_{\mathrm{el}}/\sigma_{\mathrm{inel}}$ values only 1.2$\times$ apart (Appendix A). Mismatches like these warrant a closer examination of the secondary chemistry that ensues \textit{after} the initial deposition of energy.

Historically, the decay of Bragg reflections in diffraction experiments has served as the primary metric for quantifying radiolytic damage. Although indispensable, these measurements have two aspects that dull their sensitivity to the chemical consequences of radiolysis. First, conventional techniques such as broad-beam selected-area electron diffraction lack spatial resolution, providing no real-space insight into where damage originates or how it propagates. Second, the extinction of Bragg reflections reports the loss of crystallinity rather than the chemical disintegration of the specimen. Since crystallographic long-range order typically collapses before molecular identity is erased \cite{Li2004-gw}, Bragg decay terminates in a dose regime in which the chemical consequences of radiolysis have yet to fully materialize. How can we measure the effects of radiolytic damage in a way that better disentangles the underlying physical and chemical contributions?

Ideally, some selective experiment is needed---i.e., some strategy that would perturb one regime but not the other. In this context, isotopic substitution offers a path forward. Protium ($^1$H or H) and its isotope deuterium ($^2$H or D) share indistinguishable electronic configurations and scattering cross-sections (Appendix B), rendering the physical stage of radiolysis insensitive to isotopic substitution. Conversely, perdeuteration is expected to perturb the downstream chemistry \cite{Juppe1967-do, Rayroux1960-es, Burr1960-ko, Burr1961-bj, Scarborough1962-el, Koyama1964-cs} in two informative ways. First is mobility: H $\rightarrow$ D substitution could impede the transport of reactive hydrogen radicals by doubling their mass \cite{Fryer1983-qh, Fryer1984-ji, Fryer1984-js}. Second is reactivity: perdeuteration strengthens C–D bonds relative to C–H bonds by lowering their vibrational zero-point energies (ZPEs; Fig. \ref{fig:fig1}), typically leading to differences in rates of reaction known as kinetic isotope effects (KIEs) \cite{Westheimer1961-gi, MelanderSaunders1980}. In sum, if secondary chemistry modulates radiolytic damage in TEM, perdeuteration should delay its onset and progression. However, if radiolytic damage is a physics-dominated process adequately described by cross-sections, perdeuteration should have no effect on beam sensitivity.

Here we analyze the radiolysis of the polycyclic aromatic hydrocarbon $p$-terphenyl \cite{Howie1985-yx, Li2004-gw, Pham2025-kj} and its isotopologue, $p$-terphenyl-$d_{14}$ (Fig. \ref{fig:fig2}), from three experimental vantage points spanning a wide range of probe sizes, incident wavelengths, and flux densities. In addition to Bragg-decay measurements using both electrons and X-rays, we add two complementary perspectives. First, using 4D scanning transmission electron microscopy (4D--STEM), we incorporate real-space analysis of beam-induced “impact craters” \cite{Saha2025-jq, Nia2026-hn} in virtual dark-field (VDF) images. By measuring the relative rates of damage delocalization in $p$-terphenyl vs. $p$-terphenyl-$d_{14}$, we monitor differences in the spatial extent of amorphization. Second, we leverage recent advances in monochromated electron energy-loss spectroscopy (EELS) \cite{Hachtel2018-mp} to resolve the meV-scale vibrational frequencies corresponding to sp$^2$ C–H and C–D bonds. Tracking the decay of these bond-specific signals lets us corroborate whether radiolysis consumes C–H bonds more quickly than their stronger C–D counterparts. Together these two approaches target the mobility and reactivity arguments presented above. VDF imaging adds the spatial resolution that Bragg decay alone lacks, whereas vibrational EELS supplies the chemical specificity and the extended dose range needed to characterize damage from ``cradle to grave.'' Across modalities, perdeuteration reduces the effects of radiolytic damage.

\begin{table*}[ht]
\centering
\caption{Properties of $p$-terphenyl and $p$-terphenyl-$d_{14}$: molar mass $M$, C--H/C--D vibrational frequency $\nu$ from FTIR spectroscopy, space group, and unit cell parameters. Crystallographic data were reproduced from Ref. \cite{Baudour1977-wd}.}
\label{tab:table1}
\begin{tabular*}{\textwidth}{@{\extracolsep{\fill}}lccccc@{}}
\hline
Compound & Empirical formula & $M$ (g mol$^{-1}$) & $\nu_{\mathrm{C-H/C-D}}$ (cm$^{-1}$) & Space group & Unit cell parameters ($a, b, c, \beta$) \\
\hline
$p$-terphenyl & C$_{18}$H$_{14}$ & 230.3 & 3041 & $P2_1/c$ & $8.11$ \AA, $5.61$ \AA, $13.61$ \AA, $92.07$° \\
$p$-terphenyl-$d_{14}$ & C$_{18}$D$_{14}$ & 244.4 & 2226 & $P2_1/c$ & $8.10$ \AA, $5.61$ \AA, $13.60$ \AA, $92.05$° \\
\hline
\end{tabular*}
\end{table*}

\textit{Scanning nanobeam electron diffraction}---To determine whether perdeuteration slows the spatial propagation of damage, we subjected nanocrystals of $p$-terphenyl and $p$-terphenyl-$d_{14}$ to scanning nanobeam electron diffraction. Repeated irradiation at a single dwell point causes the isotropic propagation of delocalized radiolytic damage beyond the footprint of the incident beam, phenomena previously termed “impact craters” \cite{Saha2025-jq, Nia2026-hn}. Here we turned to this technique to assess whether perdeuteration would cause the relative rates of crater expansion between $p$-terphenyl and $p$-terphenyl-$d_{14}$ to differ. X-ray and neutron diffraction studies \cite{Baudour1977-wd} have shown that $p$-terphenyl and $p$-terphenyl-$d_{14}$ share isomorphous unit cells and space-group symmetries (Table \ref{tab:table1}), and their simple molecular structures consist entirely of aromatic sp$^2$ C--C and C--H or C--D bonds (Fig. \ref{fig:fig2}).

We prepared the samples by thermally sublimating both compounds under reduced pressure ($9.6 \times 10^{-8}$~Pa) onto TEM grids coated with ultrathin carbon. We then acquired consecutive 4D--STEM scans on the resultant crystalline films at room temperature (RT), measuring protiated $p$-terphenyl first and $p$-terphenyl-$d_{14}$ later during the same session to minimize the influence of instrumental drift. A parallel probe with a 15~nm full width at half-maximum (FWHM) delivered approximately $6.0~e^{-}\,\text{\AA}^{-2}$ pixel$^{-1}$, corresponding to an absorbed dose of 21.6~MGy pixel$^{-1}$ at 300 keV ($\lambda$ = 1.97 pm). To generate the crater, we irradiated the same dwell point for approximately 200 ms between consecutive scans \cite{Saha2025-jq, Nia2026-hn}.

\begin{figure*}[b]
\includegraphics[width=6.5in]{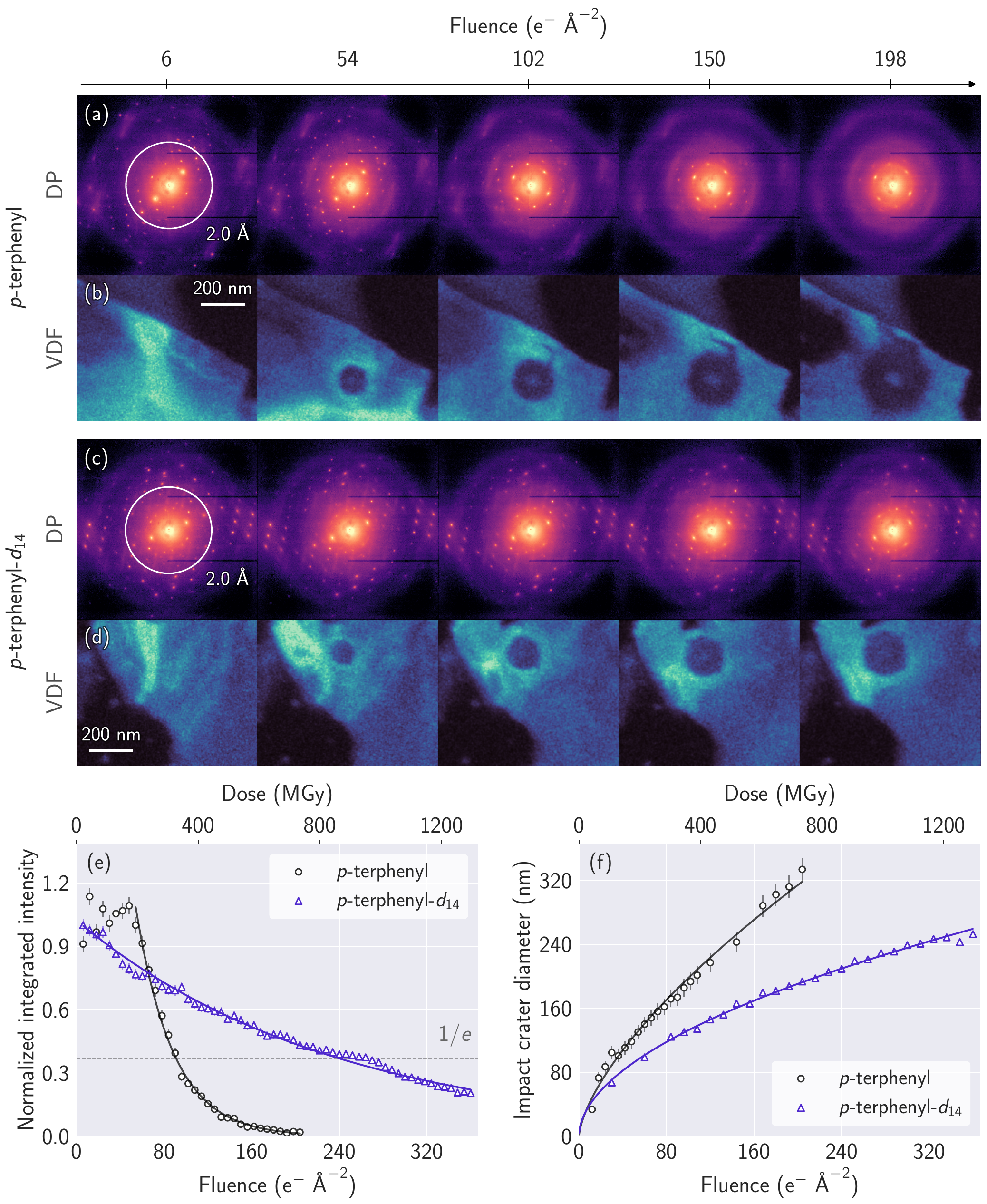}
\caption{\label{fig:fig3}\textbf{Perdeuteration suppresses the delocalization of electron beam-induced radiolytic damage.} Consecutive 4D--STEM measurements under identical irradiation conditions at 300 keV ($\lambda$ = 1.97 pm) track the fading of Bragg reflections alongside the expansion of impact craters in $p$-terphenyl (A, B) and $p$-terphenyl-$d_{14}$ (C, D). (A, C) Diffraction patterns exported from the regions isolated in (B, D). (B, D) Virtual dark-field images reconstructed from eight lower-resolution Bragg reflections in $p$-terphenyl (B) and $p$-terphenyl-$d_{14}$ (D). Each panel represents a separate 4D--STEM scan, displayed in increments of 8. (E) Integrated Bragg intensity for the $d$ < 2.0 Å reflections, overlaid with exponential fits. $p$-Terphenyl reaches the $1/e$ threshold $2.6\pm0.02\times$ more quickly than $p$-terphenyl-$d_{14}$. (F) Impact crater diameter as a function of accumulated fluence per scan, overlaid with power-law fits. Per unit fluence, the C--H crater expands $1.9\pm0.1\times$ more quickly than the C--D crater over this range.}
\end{figure*}

In diffraction space, the critical fluence required to reduce the higher-resolution $d < 2.0 ~\text{Å}$ Bragg reflections to 1/$e$ of their original values was $2.6\pm0.02\times$ higher in $p$-terphenyl-$d_{14}$ (Fig. \ref{fig:fig3}A, C, E). This radioprotective effect is similar in magnitude to the 2.4$\times$ enhancement observed by Chamberlain \textit{et al}. in coronene-$d_{12}$ at 80~keV \cite{Chamberlain2015-vq} and the $3.0\times$ difference in $G$-values between biphenyl and biphenyl-$d_{10}$ reported by Burr and Scarborough \cite{Burr1960-ko}. We then reconstructed VDF images by placing virtual reciprocal-space apertures around eight lower-resolution Bragg reflections (Fig. \ref{fig:fig3}B, D). To our excitement, the frontier of the burgeoning impact crater advanced $1.9\pm0.1\times$ more quickly in $p$-terphenyl than in $p$-terphenyl-$d_{14}$ (Fig. \ref{fig:fig3}F, S1). As both craters expanded isotropically, their edges advanced progressively smaller distances. Due to circular geometry, if each successive scan amorphizes roughly the same projected area of crystal, the same amount of freshly damaged material is distributed within a thinner ring as the circumference increases. Thus, the radius of the crater should grow approximately as the square root of the accumulated dose. The fitted power-law exponent for $p$-terphenyl-$d_{14}$ (\(0.52\pm0.01\)) was especially close to this square-root scaling, whereas the corresponding value for $p$-terphenyl (\(0.66\pm0.02\)) was similar but slightly higher.

To rationalize these observations, we propose a model spanning a gradient between physical processes at the epicenter to chemical reactions at the periphery (Fig. S2). The sustained dose absorbed at the dwell point is three orders of magnitude higher than the corresponding dose at a standard probe position, where the dwell time is only 11 µs \cite{Ercius2024-ed}. Within this ``core'' \cite{Magee1980-ym}, primary inelastic collisions indiscriminately eject low-energy secondary electrons \cite{Pimblott2007-sp, Sanche2005-br}. Since $p$-terphenyl and $p$-terphenyl-$d_{14}$ share essentially identical inelastic cross-sections, the initial yield of bond-breaking secondary electrons is unlikely to differ between isotopologues. This is akin to ``ground zero'' in a catastrophic earthquake, where strong seismic forces topple even well-fortified buildings. These secondary electrons then dissipate their energy by traversing short mean free paths on the order of a few nm \cite{Egerton2023-oq}, leaving behind an array of ionized and electronically excited molecules which dissociate to form free radicals \cite{Henglein1984-my, Pimblott2007-sp}.

For the crater to expand, these primary radicals must propagate outward and react with intact molecules to spawn secondary radicals. Next, some fraction of secondary radicals generates tertiary radicals via homolytic reactions of their own, whereas others become quenched or escape into vacuum \cite{Henglein1984-my}. This sequence continues until the final generation of propagating radicals has been neutralized. We cannot directly detect the presence of these transient intermediates without \textit{in situ} electron spin resonance (ESR) spectroscopy \cite{Jaros2025-ux}. Even in a simple molecule like $p$-terphenyl, radiolytic decomposition pathways involve many simultaneously occurring reactions \cite{Juppe1967-do}. Nevertheless, substantial evidence from classical radiation chemistry indicates that these reactions involve the cleavage of C--H or C--D bonds \cite{Juppe1967-do, Koyama1964-cs, Burr1960-ko, Burr1961-bj, Scarborough1962-el, Rayroux1960-es}, consistent with the evolution of H$_2$ as a signature byproduct of electron \cite{Leapman1995-cv}, X-ray \cite{Meents2010-ls}, and $\gamma$-ray \cite{Burr1960-ko} radiolysis of organic molecules.

In this context, we propose that perdeuteration impedes the cascade in three ways. First is the likelihood of primary scission. An electronically excited molecule may either dissociate or dispose of its excess energy nonradiatively. Due to the difference in ZPEs, some fraction of excitations that would have severed the C–H bond in $p$-terphenyl will leave the C–D bond in $p$-terphenyl-$d_{14}$ intact \cite{Juppe1967-do}. Second is geminate recombination of the radicals that \textit{do} form. If heavier D atoms diffuse more slowly than H atoms, perdeuteration should increase the probability that geminate pairs recombine before the lighter radical escapes. Similar ``caging'' arguments have been proposed to explain the reduced radiosensitivity of perhalogenated phthalocyanines \cite{Fryer1983-qh, Fryer1984-ji, Fryer1984-js}, as well as the mitigation of radiolytic damage at cryogenic temperatures \cite{stenn_specimen_1970, Glaeser1978-tw, Li2024-gu}. Both of these mechanisms lower the concentration of primary radicals, even if the initial yield of secondary electrons is the same. Third, downstream reactivity is also isotope-sensitive: the lower ZPE of C--D relative to C--H (Fig.~\ref{fig:fig1}) increases the energy required for radical-mediated hydrogen abstraction, leading to KIEs. In sum, perdeuteration could (i) reduce the concentration of radicals created per inelastic scattering event, (ii) shorten the distance they travel, and (iii) diminish how readily they react with the next bond upon arrival.

Thus, as a function of increasing radial distance from the epicenter, the process shifts in character from isotope-blind primary inelastic scattering to isotope-sensitive chemical reactions. Since the ``core'' absorbs a sustained dose far greater than the critical dose needed to extinguish diffraction, there is no difference between isotopologues at the epicenter of the crater. At the periphery of the crater, however---i.e., the chemistry-limited ``penumbra'' \cite{Magee1980-ym}---the three mechanisms described above take effect. Here the difference in ZPEs between C–H and C–D bonds is significant \cite{Juppe1967-do, Koyama1964-cs, Burr1960-ko}, just as aftershocks of the original earthquake can damage weaker structures while leaving better-designed buildings intact.

\indent \textit{Vibrational EELS---}Although slower crater expansion provides empirical evidence that perdeuteration mitigates the delocalization of radiolytic damage, neither diffraction nor imaging is a chemically specific measurement. Chemical specificity is the province of spectroscopy. During the last decade, significant progress in monochromation has granted EELS experimental access to meV-scale vibrational frequencies \cite{Hachtel2018-mp}. EEL spectra in this energy-loss regime carry bond-specific information analogous to broadened Fourier transform infrared (FTIR) or Raman spectra. For instance, Senga \textit{et al}. recently demonstrated clear differentiation of sp$^2$ C–H and C–D stretching vibrations in polystyrene derivatives at the nanoscale \cite{Senga2025-rd}. We sought to apply vibrational EELS as a quantitative, chemically specific metric to monitor radiolytic damage: i.e., to track whether vibrational signal for the C–D bonds in $p$-terphenyl-$d_{14}$ decayed more slowly upon irradiation than the C–H bonds in $p$-terphenyl at RT. 

The optimal operating requirements for vibrational EELS necessitated several changes to irradiation parameters, including the incident energy (60 keV, where the dose absorbed per unit fluence is $2.5\times$ higher than at 300 keV), semiconvergence angle (19 mrad), and exposure time (200 ms). Despite low incident beam current (1 pA), these parameters produced a relatively harsh fluence of $3.1 \times 10^3$ $e^{-} \text{\AA}^{-2}$ pixel$^{-1}$, similar to the pinpoint overexposure delivered at the epicenter of the impact crater. Since any diffraction experiment conducted under these conditions would instantly destroy crystallinity, we were initially uncertain whether we would detect any relevant vibrational signal at all. 

\begin{figure*}[b]
\includegraphics[width=\linewidth]{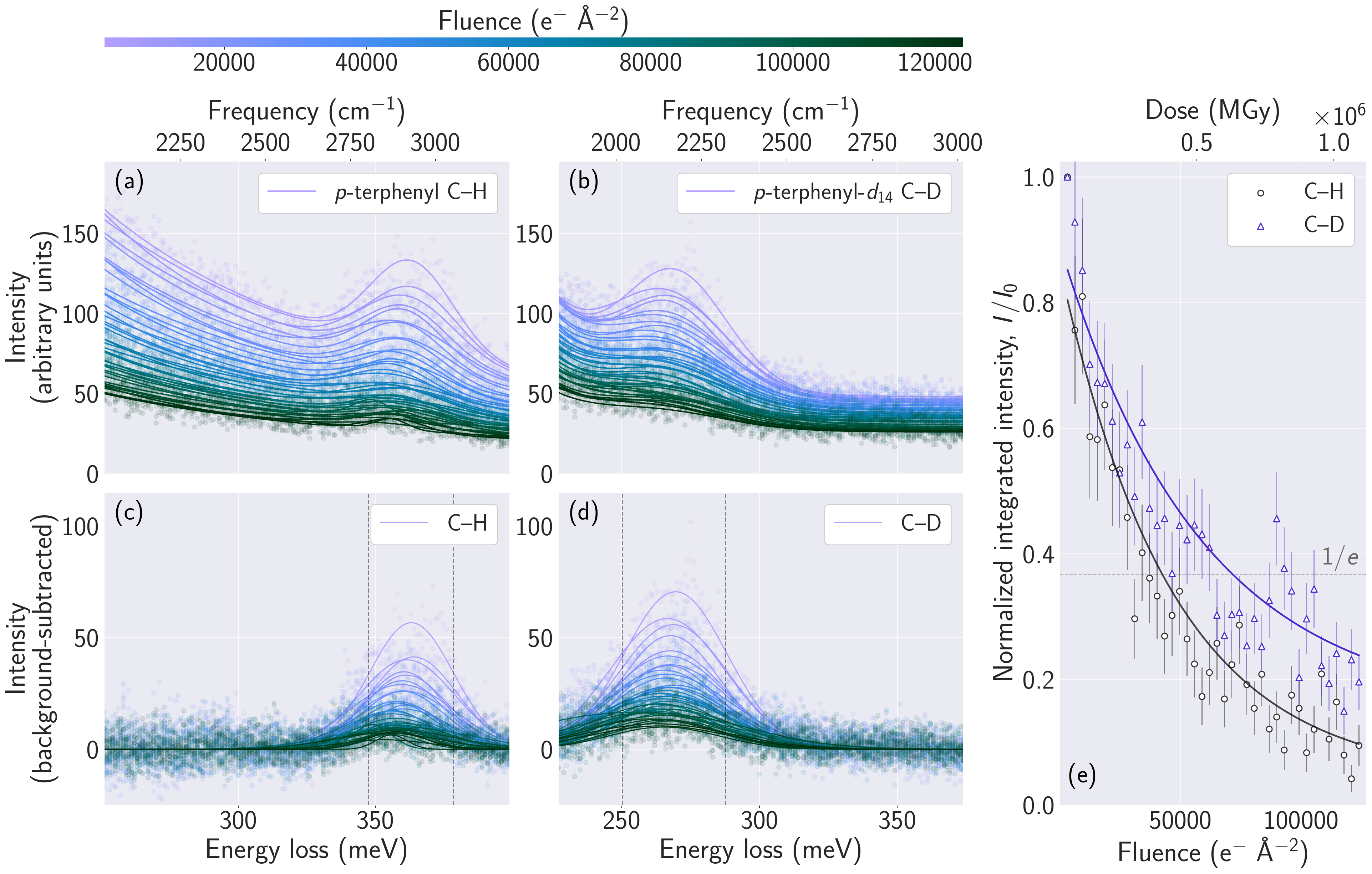}
\caption{\label{fig:fig4}\textbf{Electron energy-loss spectroscopy shows that bond-specific vibrational signals persist longer after perdeuteration.} 40 consecutive STEM--EEL spectra (A, B: raw data, C, D: background-subtracted data) were acquired under identical irradiation conditions at 60 keV ($\lambda$ = 4.87 pm). Solid lines represent Gaussian fits, whereas the dashed vertical lines superimposed on the background-subtracted spectra (C, D) represent the fitted peak centroids $\mu_{\mathrm{C-H}}=360 \pm 20~\mathrm{meV}$ and $\mu_{\mathrm{C-D}}=270 \pm 20~\mathrm{meV}$, respectively, for the first frame. (E) Normalized integrated intensity for each peak, overlaid with exponential fits. Vibrational signal for the sp$^2$ C--H bond in $p$-terphenyl decays to $1/e$ of its original intensity $1.7\pm0.3\times$ more quickly than the sp$^2$ C--D bond in $p$-terphenyl-$d_{14}$.}
\end{figure*}

Nevertheless, we successfully recorded the stretching frequencies corresponding to the sp$^2$ C–H bond in $p$-terphenyl (Fig. \ref{fig:fig4}A, C) and the sp$^2$ C–D bond in $p$-terphenyl-$d_{14}$ (Fig. \ref{fig:fig4}B, D). These vibrations were centered at 363 and 269 meV, respectively (Fig. \ref{fig:fig4}), matching the corresponding bulk FTIR spectra to within $\pm1\sigma$ (Fig. S3-4). The 94 meV separation between the sp$^2$ C–H and C–D bonds was clearly visible within the energy resolution of the experiment ($\Delta \,E = 15$ meV). We then acquired 40 consecutive STEM--EEL spectra on both compounds under identical irradiation conditions. For consistency's sake, we reloaded the same TEM grids used in the 4D--STEM experiments and navigated to an unexposed area before acquiring the data. As the strength of both signals diminished with accumulating fluence, we found that the fitted C–D peak (Fig. \ref{fig:fig4}D) decayed to $1/e$ of its initial intensity $1.7\pm0.3\times$ more slowly than C–H (Fig. \ref{fig:fig4}C, E). 

In other words, even under irradiation conditions severe enough to eliminate diffraction, the vibrational signature of the isotopically substituted bond proved more persistent. Loss of bond-specific vibrational signal is a more chemically stringent criterion than Bragg peak-fading, which only requires the comparatively gentle amorphization of the crystal lattice. For the intensities of the C–H or C–D vibrations to weaken, more radiolytic chemistry needs to happen, terminating in some fraction of the corresponding H and D atoms being irreversibly lost (e.g., as H$_2$ or D$_2$). This process leaves behind chemically damaged organic matter we can no longer describe as $p$-terphenyl. The much greater fluence required to destroy these features is a direct result of this chemical stringency, extending the radioprotective effect of perdeuteration beyond the dose regime sampled by diffraction.

\begin{figure*}
\includegraphics[width=\linewidth]{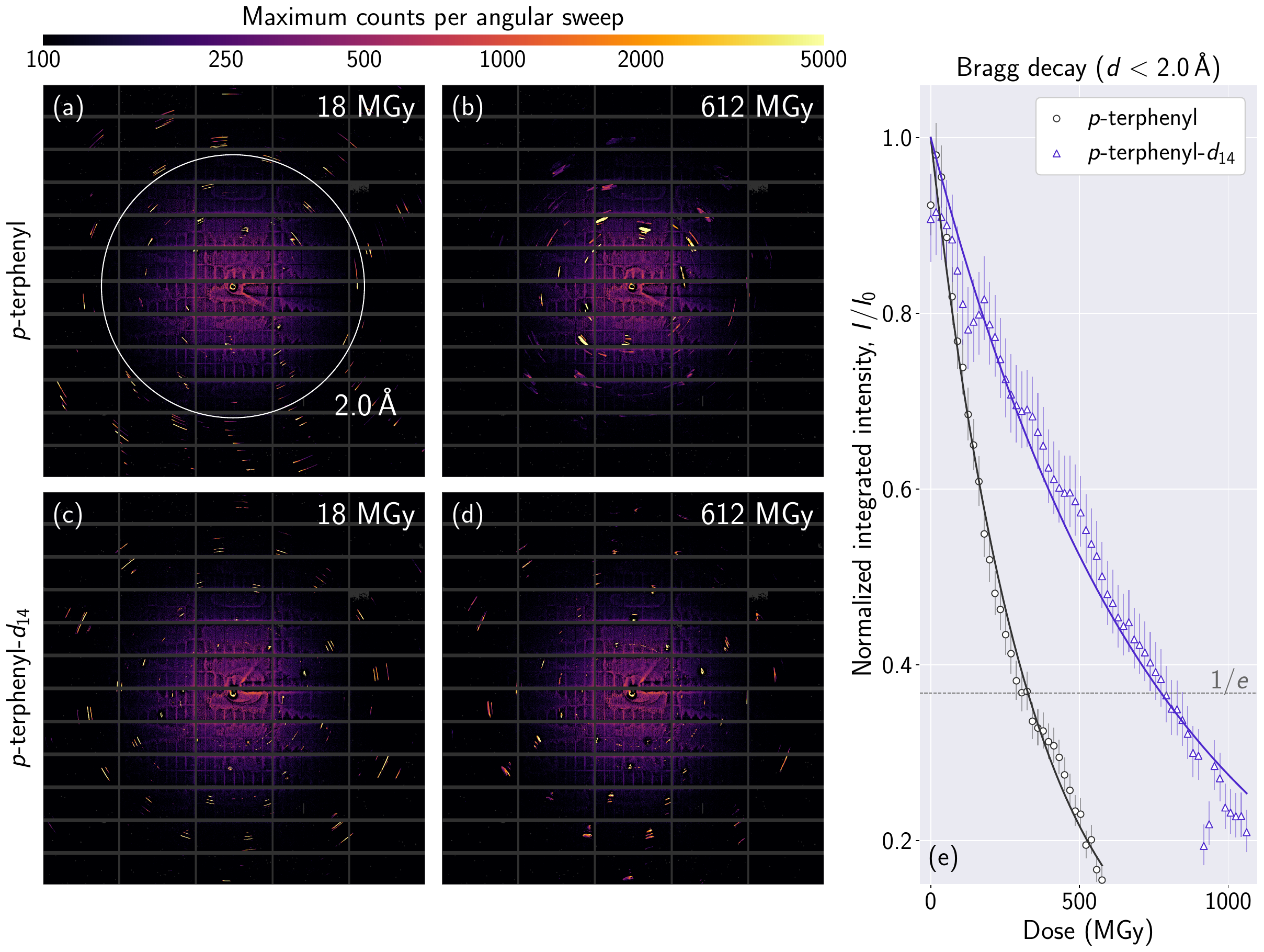}
\caption{\label{fig:fig5}\textbf{Isotope-sensitive radioprotection extends to synchrotron X-ray diffraction.} Repeated irradiation with 10 keV X-rays ($\lambda$ = 124 pm) extinguishes Bragg reflections in $p$-terphenyl (A, B) more quickly than in $p$-terphenyl-$d_{14}$ (C, D). X-ray diffraction patterns were recorded in batches of 15 consecutive 60 s exposures separated by an increment of 1°. The same angular range was sampled in each batch, leading to a cumulative absorbed dose of 18 MGy per sweep. (A--D) Each background-subtracted diffraction pattern represents a maximum projection across one sweep. After 35 consecutive sweeps, most Bragg reflections higher than $d<2.0~\text{Å}$ resolution (white circle) have faded in $p$-terphenyl (B), whereas many remain strong in $p$-terphenyl-$d_{14}$ (D). (E) Normalized integrated intensity for all Bragg peaks higher than $d<2.0~\text{Å}$ in resolution, overlaid with exponential fits. Perdeuteration increases the critical dose required to reach $1/e$ intensity by a factor of $2.4\pm0.1$.}
\end{figure*}

\textit{X-ray diffraction---}Finally, we sought to cross-validate our EM results using a different form of ionizing radiation: 10 keV X-rays ($\lambda$ = 124 pm). Macroscopic mm-scale crystals were recrystallized from the melt and mounted on nylon loops with a small droplet of polyphenyl ether. We then collected X-ray diffraction patterns comprising 15 60-second exposures acquired in angular increments of 1$^\circ$ at RT. Compared with the 15 nm probe used in our 4D--STEM experiments, the X-ray beam was much larger ($43 \times82$~µm FWHM) and delivered a substantially lower diffraction-weighted dose rate of 0.02 MGy s$^{-1}$. This necessitated consecutive days of X-ray diffraction at the synchrotron, whereas the STEM experiments took hours. Nevertheless, the results were similar: the critical dose required for the $d < 2.0 ~\text{Å}$ reflections to reach $1/e$ of their initial intensity was $2.4\pm0.1\times$ lower in $p$-terphenyl (Fig.~\ref{fig:fig5}A, B) than in $p$-terphenyl-$d_{14}$ (Fig.~\ref{fig:fig5}C, D). 

These X-ray experiments provide a useful independent test of the chemical origin of this effect. Despite significant differences in primary scattering physics---predominantly photoelectric absorption for 10~keV X-rays and valence-shell inelastic scattering for 300~keV electrons---both forms of ionizing radiation generate cascades of secondary electrons, electronically excited molecules, and reactive free radicals \cite{Holton2009-sa, Lewis2025-if}. The most salient distinction is the spatial extent of energy deposition, as the keV-scale photoelectrons generated by X-rays can travel roughly 3 µm \cite{Holton2009-sa}---much farther than the nm-scale range of the low-energy secondary electrons generated in TEM \footnote{This mismatch is what makes spatially localized crater-type phenomena difficult to resolve in our X-ray measurements, since the extent of delocalization is much smaller than the beam size.}. Nevertheless, as photoelectrons lose energy, they ultimately converge on the same reactive radical intermediates produced under electron irradiation \cite{Henglein1984-my}. These intermediates carry no memory of whether the initial excitation was sparked by a photon or an electron; their reactivity is governed by chemistry. Furthermore, at 10~keV, X-ray energy absorption in $p$-terphenyl is dominated by carbon, with negligible direct contributions from hydrogen \cite{Hubbell-Seltzer2004} (Fig.~S6). Replacing H with D therefore leaves the primary absorption probability per molecule essentially unchanged. Comparable radioprotection across the X-ray and electron diffraction measurements (Table~\ref{tab:table2}) is consistent with a shared chemical origin rather than any effect arising from the physical stage of radiolysis \cite{Wang2009-fd}.

\begin{table*}[ht]
\centering
\caption{Comparison of radioprotective factors across experiments. Critical dose refers to the point at which the intensity of the signal drops to $1/e$ of its original value.}
\label{tab:table2}
\setlength{\tabcolsep}{4pt}
\begin{tabular*}{\textwidth}{@{\extracolsep{\fill}}lcccc@{}}
\hline
Experiment & Energy (keV) & $p$-terphenyl & $p$-terphenyl-$d_{14}$ & Ratio \\
\hline
4D--STEM diffraction critical dose (MGy)
 & $300$ & $327\pm2$ & $865\pm5$ & $2.64\pm0.02$ (D/H) \\
X-ray diffraction critical dose (MGy)
 & $10$ & $330\pm10$ & $770\pm20$ & $2.4\pm0.1$ (D/H) \\
EELS critical dose ($10^5$~MGy)
 & $60$ & $3.8\pm0.5$ & $6.3\pm0.9$ & $1.7\pm0.3$ (D/H) \\
Crater growth ($\mathrm{nm}$ per unit fluence)
 & $300$ & $1.3\pm0.04$ & $0.70\pm0.01$ & $1.9\pm0.1$ (H/D) \\
\hline
\end{tabular*}
\end{table*}

\indent \textit{Discussion---}As isotopologues, $p$-terphenyl and $p$-terphenyl-$d_{14}$ present the same electronic scattering target to an incident keV-scale electron or X-ray. Metrics based on inelastic cross-sections \cite{Parsons1972-yf, Escovitz1976-ay, Egerton1976-dg, Henderson1995-xt, Peet2019-oa} would predict no difference in radiosensitivity between them. Nonetheless, the measurements shown here demonstrate that $p$-terphenyl-$d_{14}$ exhibits slower Bragg decay, reduced crater expansion, and greater persistence of bond-specific spectroscopic signatures relative to $p$-terphenyl. Just as two specimens exposed to the same flux can absorb different doses (in MGy) due to elemental composition \cite{Holton2009-sa}, two specimens absorbing the same dose can sustain different amounts of damage due to chemical bonding and reactivity. Isotopic substitution confers radioprotection by reducing the amount of damage inflicted per unit dose. Although the physics of primary inelastic scattering is isotopically agnostic, the secondary chemistry governing the amplification of radiolytic damage is not---thus explaining why $p$-terphenyl-$d_{14}$ exhibits higher radioresistance relative to $p$-terphenyl. Since the extent of radioprotection conferred is tied to chemistry, perdeuteration is likely to have varying degrees of efficacy for different organic molecules (e.g., aliphatic compounds).

An alternative explanation is the reduced susceptibility of heavier D atoms to knock-on displacement \cite{Chamberlain2015-vq}, which occurs when an elastic collision transfers sufficient momentum to an atomic nucleus to displace the atom \cite{Egerton2015-tx}. However, because this type of high-angle elastic scattering is very infrequent relative to inelastic scattering, radiolysis is considered the predominant damage mechanism in organic specimens \cite{Egerton2015-tx, Egerton2013-ss, Glaeser2016-xi}. For example, in carbon at 100 keV, Cosslett estimated that only 1 in 10$^{6}$ scattering events involves a knock-on collision, whereas 1 in 150 leads to ionization \cite{Cosslett1978-ei}. Thus, although deuterium's lower susceptibility to knock-on damage could play some minor role in bestowing radioprotection, the probability of knock-on displacement significantly damaging organic crystals is negligible relative to radiolysis. A knock-on mechanism is also difficult to reconcile with our X-ray results, since 10 keV photons neither directly interact with atomic nuclei nor carry sufficient momentum to displace atoms. Conversely, isotope-sensitive chemistry provides a consistent explanation for radioprotection across \textit{all} forms of ionizing radiation, including conditions where knock-on displacement is insignificant.

\textit{Conclusion}---These experiments trace the trajectory of radiolysis from reciprocal space to real space to chemical space. Especially when situated in historical context \cite{Rayroux1960-es, Burr1960-ko, Burr1961-bj, Scarborough1962-el, Koyama1964-cs}, the results suggest that radiolytic damage to organic specimens is more accurately understood as a chemical limit rather than a physical one. Specimen-side modification targeting the underlying radiation chemistry complements beam-side strategies such as ``leapfrog'' STEM scanning \cite{Egerton2017-xn, Velazco2022-ec, Jannis2022-yw} or raising the accelerating voltage \cite{Thomas1970-xz, glaeser_limitations_1971, Ohno2002-xi, Drummy2004-tn}, both of which act by optimizing the spatial distribution or probability of the initial energy deposition. Unlike perdeuteration, however, they cannot alter the specimen’s downstream radical chemistry \textit{after} energy has been deposited. Perdeuteration is best classified alongside cryogenic cooling, which is also a specimen-side strategy that acts largely by suppressing radical diffusion. These effects could complement each other. We anticipate that perdeuteration---particularly alongside techniques such as 4D--STEM and vibrational EELS---could serve as a useful tactic for both mitigating and mechanistically probing radiolytic damage in beam-sensitive organic and biological materials.

\newpage

\begin{acknowledgments}
\indent \small{\textit{Acknowledgments}: The authors thank S. Welborn and A. Pattison for technical support, as well as J. Siu for useful discussions.

\indent \textit{Funding}: Work at the Molecular Foundry was supported by the Office of Science, Office of Basic Energy Sciences, of the U.S. Department of Energy under Contract No. DE-AC02-05CH11231 and Proposal Nos. MFD-09707 and MFD-10658. This research used resources of the National Energy Research Scientific Computing Center (NERSC), a U.S. Department of Energy Office of Science user facility located at Lawrence Berkeley National Laboratory, operated under Contract No. DE-AC02-05CH11231. This work was supported by the Laboratory Directed Research and Development Program of Lawrence Berkeley National Laboratory under U.S. Department of Energy Contract No. DE-AC02-05CH11231. Work at beamline 8.3.1 of the Advanced Light Source was supported by National Institutes of Health Grant Nos. R01 GM124149 and P30 GM124169, as well as the Integrated Diffraction Analysis Technologies program of the U.S. Department of Energy Office of Biological and Environmental Research. The Advanced Light Source is a national user facility operated by Lawrence Berkeley National Laboratory on behalf of the U.S. Department of Energy under Contract No. DE-AC02-05CH11231. S.S.N. was supported by the National Institutes of Health, National Institute of General Medical Sciences under Grant No. T32GM145388. M.M. was funded by a Scialog fellowship. S.S. acknowledges the support of Arizona State University startup funds, the Eyring Materials Center, and the U.S. Army Research Office Early Career Program.}

\indent \textit{Competing interests}: The authors declare no competing interests.

\indent \textit{Data availability}: All 4D-STEM and EELS data will be publicly available on Zenodo (DOI: \href{https://dx.doi.org/10.5281/zenodo.25077570}{\texttt{10.5281/zenodo.25077570}}). The X-ray data exceed Zenodo's 50 GB limit but will be available on request from the authors.

\end{acknowledgments}

\newpage

\appendix
\section{APPENDIX A: MISMATCH BETWEEN CROSS-SECTION RATIO AND CRITICAL FLUENCE}
Here we compile (i) the critical fluence, (ii) the empirical formula, (iii) the effective atomic number $Z_{\mathrm{eff}}$, and (iv) the estimated elastic-to-inelastic scattering cross-section ratio, $\sigma_{\mathrm{el}}/\sigma_{\mathrm{inel}}$, at 100 keV for a representative set of beam-sensitive specimens (Table~\ref{tab:table3}). Critical fluence values were taken from Ref. \cite{Egerton2019-hx}. The goal is to illustrate the limited dynamic range intrinsic to $\sigma_{\mathrm{el}}/\sigma_{\mathrm{inel}}$ across typical organic and biomolecular compounds, in contrast to the orders-of-magnitude spread in critical fluence.

\begin{table*}[ht]
\centering
\caption{\label{tab:table3}
Critical fluence obtained from Bragg decay measurements, alongside $Z_{\mathrm{eff}}$ and estimated total elastic-to-inelastic cross-section ratios at 100\,keV. All critical fluence values were reproduced from Ref. \cite{Egerton2019-hx}, and all cross-sections were calculated using the approximations given in Ref. \cite{Langmore1992-kt}.}
\begin{tabular*}{\textwidth}{@{\extracolsep{\fill}}lcccc@{}}
\hline
Compound & Empirical formula & $Z_{\mathrm{eff}}$ & Critical fluence ($e^-$\AA$^{-2}$) & $\sigma_{\mathrm{el}}/\sigma_{\mathrm{inel}}$ \\
\hline
Bacteriorhodopsin      & \ce{C1280H1969N291O334S9}         & 3.73 & 0.5   & 0.350 \\
Glycine                & \ce{C2H5NO2}                      & 4.00 & 1.6   & 0.375 \\
Polyethylene           & \ce{H3C}--\ce{(C2H4)_n}--\ce{CH3}  & 2.66 & 6.0   & 0.251 \\
Coronene               & \ce{C24H12}                       & 4.33 & 70    & 0.406 \\
Phthalocyanine         & \ce{C32H18N8}                     & 4.58 & 120   & 0.429 \\
\hline
\end{tabular*}
\end{table*}
For each compound, we calculate the effective atomic number
\begin{equation}
Z_{\mathrm{eff}}=\frac{\sum_i n_i Z_i}{\sum_i n_i},
\end{equation}
where $n_i$ is the stoichiometric count of atoms in the empirical formula and $Z_i$ is the corresponding atomic number. $Z_{\mathrm{eff}}$ provides a compact estimate of the average elemental composition. We then use the elastic and inelastic atomic cross-section approximations provided in Ref. \cite{Langmore1992-kt}:
\begin{equation}
\sigma_{\mathrm{el}} \approx \frac{1.4\times 10^{-6}\,Z^{3/2}}{\beta^2}
\left(1-\frac{0.26Z}{137\beta}\right)\ \mathrm{nm}^2, 
\end{equation}

\begin{equation}
\sigma_{\mathrm{inel}} \approx \frac{1.5\times 10^{-6}\,Z^{1/2}}{\beta^2}
\ln\!\left(\frac{2}{\theta_c}\right)\ \mathrm{nm}^2,
\end{equation}

\begin{equation}
\theta_c=\frac{E}{\beta^2\,(E_0+m_ec^2)},
\end{equation}
setting the energy loss $E$ associated with an average inelastic collision as $E\simeq 20$\,eV. In these calculations, we substitute $Z\to Z_{\mathrm{eff}}$ and evaluate the ratio at $E_0=100$\,keV to match the accelerating voltage used to generate the tabulated values. 

\section*{APPENDIX B: INSENSITIVITY OF ELECTRON SCATTERING CROSS-SECTIONS TO ISOTOPIC SUBSTITUTION}

\label{app:recoil_HD}

\noindent Most derivations of the differential elastic cross-section use Rutherford-Mott scattering expressions \cite{Mott1929-nq} dependent only on the atomic number $Z$, treating the nuclear mass $M$ as infinitely large. This approximation is reasonable because $M$ is orders of magnitude larger than the electron rest mass $m_e$. Since $Z$ is identical for any pair of isotopes, H and D have identical elastic cross-sections under these approximations. 

\begin{table*}[ht]
\centering
\caption{Fractional change in the differential elastic-scattering cross section arising from the recoil factor $F$ in the Mott-Rosenbluth equation, using $M_Hc^2=0.938$ GeV and $M_Dc^2=1.875$ GeV. Chosen values for $E_0$ and $\theta$ correspond to experimental parameters typical for small-molecule diffraction in a TEM.}
\label{tab:table4}
\begin{tabular*}{\textwidth}{@{\extracolsep{\fill}}lccc@{}}
\hline
$E_0$ (keV) & $\theta$ (mrad) & $\Delta$ & $\Delta$ (ppb) \\
\hline
300 & 12.3 & $1.20\times 10^{-8}$ & 12.0 \\
200 & 15.6 & $1.29\times 10^{-8}$ & 12.9 \\
120 & 20.9 & $1.39\times 10^{-8}$ & 13.9 \\
\hline
\end{tabular*}
\end{table*}

To properly account for $M$, however, we use the differential elastic-scattering expression given by Rosenbluth \cite{Rosenbluth1950-hp, Minten1969-rs}, which does include an $M$-dependent recoil correction factor:
\begin{equation}
		\frac{d \sigma_{\mathrm{el}}}{d \Omega}=\frac{Z^2\alpha^{2}}{4 E_{0}^{2} \sin^{4}(\frac{\theta}{2})} \, \underbrace{\frac{\cos ^{2} (\frac{\theta}{2})}{1+\left(\frac{2 E_{0}}{M}\right) \sin ^{2}(\frac{\theta}{2})}}_{\text {recoil factor}},
	\end{equation}
	where $\alpha$ is the fine-structure constant, $\theta$ is the scattering angle, and $E_0$ is the incident electron energy imparted by the accelerating voltage. Recasting $M$ as the nuclear rest energy $M c^2$ to match $E_0$, we can define the recoil factor $F$ as
	\begin{equation}
		F=\frac{\cos ^{2} (\frac{\theta}{2})}{1+\left(\frac{2 E_{0}}{Mc^2}\right) \sin ^{2}(\frac{\theta}{2})}.
	\end{equation}
 Since the keV-scale incident energy of an impinging electron in TEM is orders of magnitude smaller than the GeV-scale nuclear rest energy, $F$ ultimately evaluates to ppb-scale differences between H and D. Here we calculate the ratio
\begin{equation}
\Delta= \frac{F_D}{F_H}-1=\frac{1+\left(\frac{2 E_0}{M_H c^2}\right) \sin ^{2}(\frac{\theta}{2})}{1+\left(\frac{2 E_0}{M_D c^2}\right) \sin ^{2}(\frac{\theta}{2})}-1,
\end{equation}
where $M_Hc^2=0.938$ GeV and $M_Dc^2=1.875$ GeV. We compile the results for three scenarios representative of coherent Bragg scattering in TEM in Table \ref{tab:table4}. We find the differences between H and D trivial in all cases. In sum, even if we choose a differential elastic-scattering expression that explicitly incorporates the nuclear mass, isotopic differences enter only through $F$, whose already minimal influence is further suppressed by the small values of $\theta$ relevant to diffraction. Finally, since isotopic substitution leaves electronic structure unchanged, the inelastic cross-sections remain effectively indistinguishable between H and D.

\bibliography{main.bib}

\end{document}